\documentclass[10pt,journal,twocolumn]{IEEEtran}
\usepackage{amsmath,amsfonts}
\usepackage{algorithmic}
\usepackage{algorithm}
\usepackage{array}
\usepackage[caption=false,font=normalsize,labelfont=sf,textfont=sf]{subfig}
\usepackage{textcomp}
\usepackage{stfloats}
\usepackage{url}
\usepackage{verbatim}
\usepackage{graphicx}
\usepackage{cite}
\usepackage{float} 
\usepackage{subcaption}
 \usepackage{multirow}
 \usepackage{caption}
\usepackage{threeparttable}
\usepackage{amsthm}
\usepackage{arydshln}
\usepackage{amssymb}
\usepackage{amsmath}
\usepackage{longtable}
\usepackage{array}
\usepackage{graphicx}
 \usepackage{multirow}
\usepackage{color}
\usepackage{enumerate}
\usepackage{booktabs}
\usepackage{longtable}
\usepackage[latin1]{inputenc}

\newtheorem{theorem}{Theorem}
\newtheorem{lemma}{Lemma}

\newtheorem{corollary}{Corollary}
\newtheorem{remark}{Remark}

\newcommand{\wt}{\mathrm{wt}}
\newcommand{\wtwo}{\omega_{2}}
\newcommand{\F}{\mathbb{F}}
\newcommand{\Z}{\mathbb{Z}}
\newcommand{\T}{\mathcal{T}}
\newcommand{\cc}{\mathcal{C}}

\begin{document}

\title{Binary Self-Dual Cyclic Codes with Improved Minimum Distances Beyond the\\ Square-Root Bound}
\author{Ziling Heng, Qin Du
\thanks{Q. Du and Z. Heng are with the School of Science, Chang'an University, Xi'an 710064, China,  and also with the State Key Laboratory of Integrated Services Networks, Xidian University, Xi'an 710071, China (email: 15535565189@163.com, zilingheng@chd.edu.cn). \emph{(Corresponding author: Qin Du)}}
\thanks{Z. Heng's research was supported in part by the National Natural Science Foundation of China under Grant 12271059 and in part by the Natural Science Basic Research Program of Shaanxi (No. 2026JC-YXQN-030)}.}

\maketitle

\begin{abstract}
Self-dual cyclic codes are important in coding theory and are related to combinatorial
designs, lattices and quantum error-correcting codes. The square-root bound is a natural
distance benchmark for such codes. Recently, Wang, Song, Zheng, Chen and Ding
\cite{WSZCD} gave four infinite constructions of binary self-dual cyclic codes of length
$2^{m+1}-2$ beyond this benchmark. However, their exact distances are known only in some
cases, and the available lower bounds leave room for sharper analyses in the admissible
parameter ranges.

For the second construction of \cite{WSZCD} with $t_i\ge 2$, we prove the exact values
$d(\cc)=2^{\frac{m}{2}+1}$ and $d(\cc^{\perp})=2^{\frac{m}{2}}-1$, and hence
$d(\cc')=2^{\frac{m}{2}+1}-2$ exactly. For the BCH-based constructions, we derive
$d(\cc')\ge 2\delta+2$ for every odd $m\ge 11$ and every integer
$\delta\le 2^{\frac{m-1}{2}}+2$, which gives $d(\cc')\ge 2^{\frac{m+1}{2}}+6$ at
$\delta=2^{\frac{m-1}{2}}+2$. At the maximal designed distance
$\delta=2^{\frac{m-1}{2}}+2^{\frac{m-5}{2}}$, our bounds are $158$, $322$ and $642$
for $m=13,15,17$, improving the corresponding best bounds of \cite{WSZCD}.
We also obtain a uniform comparison over the admissible range of Theorem~39 of
\cite{WSZCD}.

We determine exact parameters for several short self-dual binary cyclic codes, including
the $[146,73,16]$ code at a length not covered by \cite{WSZCD}, and show that $[30,15,6]$
and $[62,31,10]$ are optimal among binary self-dual codes. A multiplier-equivalence analysis distinguishes the relevant codes from the second construction and their counterparts from the first construction. Finally, the
codes retain cyclic structure, and the composite codes admit a Plotkin-type decoder built
from BCH-type component decoders.
\end{abstract}


\section{Introduction}\label{sec:intro}

\IEEEPARstart{S}{elf-dual} codes form one of the most intensively studied classes of linear
codes. They are important not only in coding theory but also in other branches of mathematics,
because of their intimate connections with combinatorial designs, unimodular lattices and
modular forms, and because dual-containing binary codes give rise to quantum error-correcting
codes through the Calderbank--Shor--Steane (CSS) construction. Self-dual cyclic codes therefore
combine rich algebraic structure with the implementation advantages of cyclicity.

Let $\F_2$ be the binary field. An $[n,k,d]$ binary code is a $k$-dimensional subspace of
$\F_2^{n}$ with minimum distance $d$, and it is called \emph{self-dual} if it equals its
Euclidean dual (see Section~\ref{sec:prelim} for the precise definitions). The minimum
distance $d$ of a self-dual binary code of length $n$ is at most $4\lfloor \frac{n}{24}\rfloor+4$
(with a small exception at $n\equiv 22 \pmod{24}$) by the classical upper bound of Mallows and
Sloane \cite{MS73}, later refined by Rains \cite{Rai98}; hence $d$ is at most linear in $n$.
On the other hand,
lower bounds on $d$ for self-dual codes are much harder to obtain, and the existence of an
infinite family of self-dual binary cyclic codes with a lower bound of the form $c\sqrt{n}$
for a constant $c>1$ remained open for a long time.

\subsection{Related work}

The first systematic study of binary self-dual cyclic codes was carried out by Sloane and
Thompson \cite{ST}, who initiated their classification. In 2009, Heijne and Top \cite{HjT}
constructed the first infinite family of such codes, with lengths $n_i$ and minimum
distances $d_i\ge\frac{1}{2}\sqrt{n_i+2}$; this provided a square-root-like lower bound with
constant $c=\frac{1}{2}$.

A major advance came with Chen and Ding \cite{CD}. By proving a generalized van Lint
theorem, they constructed infinite families of self-dual cyclic codes over $\F_{2^s}$ with
square-root-like lower bounds. One infinite binary subfamily attains $d\ge\sqrt n$, while
another subfamily over $\F_{2^s}$, $s\ge2$, has a lower bound better than the square-root
bound. They then posed the open problem of whether an infinite family of binary self-dual
cyclic codes can have a lower bound better than $\sqrt n$.

This problem was answered affirmatively by Wang, Song, Zheng, Chen and Ding \cite{WSZCD}.
They presented four constructions of self-dual binary cyclic codes of length $2^{m+1}-2$
whose minimum distances are bounded below by a function exceeding the square-root bound.
We use these constructions as our point of departure and denote them by (C1)--(C4).
Here C1 and C2 are the two even-parameter constructions based on weight-constrained
defining sets, C3 is the corresponding odd-parameter construction of this type, and
C4 is the BCH-based construction;
their precise definitions are recalled where they are used.

Very recently, Huang, Zhang and Zhao \cite{HZZ26} extended the Chen--Ding construction to
the case of \emph{even} order $\mathrm{ord}_n(q)$. They obtained Euclidean self-dual cyclic
codes over $\F_{2^s}$, $s\ge2$, with $d\ge q^{\frac{m+1}{2}}+3$; binary Euclidean self-dual
cyclic codes with $d\ge2^{\frac{m+1}{2}}$ (Theorem~6); and Hermitian self-dual cyclic codes over
$\F_{q_1^2}$ with square-root lower bounds (Theorems~8, 10 and 12).

Beyond cyclic codes, known infinite families of \emph{non-cyclic} self-dual codes over
finite fields with square-root-like lower bounds include the extended odd-like quadratic residue
codes, for which $d^2-d+1\ge n$ (see Chapter~16 of \cite{MS}); the quasi-cyclic $[2q+2,q+1]$ codes
of Karlin \cite{Kar}, where $q\equiv3\pmod8$ is a power of an odd prime and
$(d-1)^2-(d-1)+1\ge2q+1$; the Pless symmetry codes \cite{Ple}; the generalized
Reed--Muller codes \cite{KLP}; and families of negacyclic codes (see \cite{WSZCD} and the
references therein).

For the constructions of \cite{WSZCD}, exact distances for several codes and the
sharpest bounds obtainable from their defining sets remain to be determined.

\subsection{Motivation and contributions}

The unresolved quantitative questions above motivate the present paper. Minimum distance
is the principal performance measure of an error-correcting code; at a fixed length, a
larger value improves both error correction and the parameters of the derived lattice and
quantum stabilizer constructions. The C2 and BCH-based constructions are the focus of the
new distance analysis; as cyclic codes, they retain LFSR encoding, and the composite
construction admits a Plotkin-type component decoder (Section~\ref{sec:impl}). We
therefore seek sharper distance bounds
for these families without sacrificing implementability.

Our main contributions are as follows.

\begin{enumerate}
\item In Construction (C2), for auxiliary parameters $t_i\ge 2$ we prove the \emph{exact}
values $d(\cc)=2^{\frac{m}{2}+1}$ and $d(\cc^{\perp})=2^{\frac{m}{2}}-1$; consequently the resulting
self-dual code satisfies $d(\cc')=2^{\frac{m}{2}+1}-2$ \emph{exactly}, which improves the bound of
Theorem~26 of \cite{WSZCD} from $2^{\frac{m}{2}}+2^{\frac{m}{2}-1}$ to the exact value $2^{\frac{m}{2}+1}-2$ (for
$m=8,10,12$: from $24,48,96$ to the exact values $30,62,126$). The exactness of $d(\cc)$ is
proved by exhibiting the product of independent trace functionals, which is the standard
minimum-weight construction for Reed--Muller codes (see Section~1.10 of \cite{HP} and Chapter~13 of \cite{MS}), and that of
$d(\cc^{\perp})$ by a subfield-indicator codeword; neither appears in \cite{WSZCD}.
\item The BCH-based constructions of \cite{WSZCD} are analyzed more sharply over \emph{ranges} of the
designed distance: for every odd $m\ge 11$ and every integer $\delta\le 2^{\frac{m-1}{2}}+2$ we obtain
the closed form $d(\cc')\ge 2\delta+2$, whose maximum is $2^{\frac{m+1}{2}}+6$ at
$\delta=2^{\frac{m-1}{2}}+2$ (improving Theorems~34 and 39 of \cite{WSZCD} by $4$ and $2$,
respectively); at
the maximal designed distance $\delta=2^{\frac{m-1}{2}}+2^{\frac{m-5}{2}}$ of the dual-containment
argument, the long-progression dual bounds give, for $m=13,15,17$,
$[16382,8191,\ge 158]$, $[65534,32767,\ge 322]$ and $[262142,131071,\ge 642]$, which
exceed the best bounds attainable from Theorems~34 and 39 of \cite{WSZCD} ($\frac{130}{142}$,
$\frac{258}{284}$ and $\frac{514}{568}$) by $\frac{28}{16}$, $\frac{64}{38}$ and $\frac{128}{74}$, respectively; and
Corollary~\ref{cor:even} shows that the same devices give bounds that are never
smaller than those of Theorem~39 of \cite{WSZCD} over its \emph{whole} admissible range of designed
distances and strictly larger in its lower part. Separately, for $m=11$ the basic
choice $\delta=34$ gives $[4094,2047,\ge 70]$ together with the sharpened dual distance
$d(\cc_{34}^{\perp})\ge 86$.
\item The exact parameters of several short self-dual binary cyclic codes are determined
(Table~\ref{tab:exact}), including the new code $[146,73,16]$ at a length not covered by
\cite{WSZCD};
among them, $[30,15,6]$ and $[62,31,10]$ attain Rains' shadow bound and are therefore
optimal among binary self-dual codes, and all short codes are compared with the tables of
best known codes \cite{Grassl}.
\item We give a multiplier-equivalence analysis for the admissible C2 instances: for
$m=6$ (where C2 has $t_1=1$) and for $m=8,10,12$ with $t_i=2$, no admissible
multiplier maps the C2 code to the corresponding C1 code. The case $m=4$ is not
a C2 instance.
\end{enumerate}

All the numerical results in this paper were verified by independent computer programs
(cyclotomic-coset enumeration, exact minimum-distance computation by complete enumeration of
the codes for dimensions up to $27$, meet-in-the-middle searches for low-weight codewords of
the duals, and BCH/Hartmann--Tzeng bound evaluation).

\subsection{Organization}

The rest of this paper is organized as follows. Section~\ref{sec:prelim} introduces the
notation and the auxiliary results used throughout the paper. Section~\ref{sec:familyA}
presents our improved analysis of Construction (C2). Section~\ref{sec:oddm} presents sharper
bounds for the BCH-based constructions of \cite{WSZCD} with odd $m$.
Section~\ref{sec:exact} determines the exact parameters of several short codes and
discusses encoding, decoding and the resulting practical parameters.
Section~\ref{sec:compare} compares the new bounds in detail with those of \cite{WSZCD} and
analyses the equivalence of the new codes with the previously known ones.
Section~\ref{sec:concl} concludes the paper.

\section{Preliminaries and auxiliary results}\label{sec:prelim}

Throughout this paper, let $n$ be an odd positive integer, let $m=\mathrm{ord}_{n}(2)$ be the
multiplicative order of $2$ modulo $n$, and let $\alpha$ be a primitive $n$-th root of unity
in the finite field $\F_{2^m}$.

\subsection{Notation}

\begin{itemize}
\item For an integer $0\le a\le n-1$ with $2$-adic expansion
$a=\sum_{i=0}^{m-1}a_i2^i$, $a_i\in\{0,1\}$, let $\bar a=(a_0,a_1,\dots,a_{m-1})$ and let
$\wtwo(\bar a)=\sum_{i=0}^{m-1}a_i$ denote the Hamming weight of $\bar a$.
\item For $0\le a\le n-1$, the \emph{$2$-cyclotomic coset} of $a$ modulo $n$ is
\[
C_a=\{a2^i \bmod n: 0\le i\le m-1\}\subseteq\Z_n,
\]
where $\Z_n$ denotes the ring of integers modulo $n$.
\item A \emph{cyclic code} $\cc$ of length $n$ over $\F_2$ is identified with an ideal of the
polynomial ring $\F_2[x]/(x^n-1)$; it has a unique monic \emph{generator polynomial}
$g(x)\mid x^n-1$ and a \emph{check polynomial} $h(x)=\frac{x^n-1}{g(x)}$. The \emph{defining set}
of $\cc$ (with respect to $\alpha$) is
\[
\T(\cc)=\{0\le a\le n-1: g(\alpha^a)=0\},
\]
so that $g(x)=\prod_{a\in\T(\cc)}(x-\alpha^a)$; note that $\T(\cc)$ is a union of
$2$-cyclotomic cosets. We set
\[
\T(\cc)^{-1}=\{n-i \bmod n : i\in\T(\cc)\}.
\]
\item For a polynomial $p(x)$ over $\F_2$ we write $p^{*}(x)=x^{\deg p}p(x^{-1})$ for its
reciprocal.
\item For $\beta\in\F_{2^m}$, $\mathrm{Tr}(\beta)=\beta+\beta^{2}+\cdots+\beta^{2^{m-1}}$
denotes the \emph{absolute trace} to $\F_2$; the trace form
$(\gamma,\beta)\mapsto\mathrm{Tr}(\gamma\beta)$ is nondegenerate, so every basis
$\{\gamma_0,\dots,\gamma_{m-1}\}$ of $\F_{2^m}$ over $\F_2$ has a \emph{dual basis}
$\{\theta_0,\dots,\theta_{m-1}\}$ characterized by
$\mathrm{Tr}(\theta_i\gamma_j)=\delta_{ij}$ (Kronecker symbol).
\item For a positive integer $b$, $\nu_2(b)$ denotes its $2$-adic valuation (the exponent of
$2$ in $b$), and for a statement $S$ we write $[S]=1$ if $S$ holds and $[S]=0$ otherwise
(Iverson bracket); e.g.\ $[s\text{ odd}]=1$ for odd $s$ and $0$ for even $s$.
\item For a linear code $\cc$, we denote by $d(\cc)$ its minimum distance and by
$\cc^{\perp}$ its Euclidean dual. For two linear codes $\cc_1,\cc_2$ of the same length $n$,
the \emph{Plotkin sum} is
\[
\mathrm{Plotkin}(\cc_1,\cc_2)=\{(\mathbf u\mid\mathbf u+\mathbf v):\mathbf u\in\cc_1,\
\mathbf v\in\cc_2\},
\]
which has parameters $[2n,\,k_1+k_2,\,\min\{2d_1,d_2\}]$ \cite{Plotkin}.
\end{itemize}

\subsection{Auxiliary lemmas}

\begin{lemma}[Theorem~4.4.9(iv) and Theorem~4.4.11 of \cite{HP}]\label{lem:dual}
Let $\cc$ be a binary cyclic code of odd length $n$ with defining set $\T(\cc)$. Then
\begin{enumerate}
  \item[(i)] $\T(\cc^{\perp})=\Z_n\setminus\T(\cc)^{-1}$;
  \item[(ii)] $\cc$ is dual-containing if and only if $\T(\cc)\cap\T(\cc)^{-1}=\emptyset$;
  \item[(iii)] $\cc$ is self-orthogonal if and only if $\T(\cc)\cup\T(\cc)^{-1}=\Z_n$.
\end{enumerate}
\end{lemma}

\begin{lemma}[Theorem~1 of \cite{CD}]\label{lem:vl}
Let $q$ be a power of $2$ and let $n$ be odd. Let $\cc_1\subseteq\F_q^n$ be a cyclic code with generator polynomial $g_1(x)\in\F_q[x]$ and let $\cc_2\subseteq\F_q^n$ be a cyclic code generated by $g_1(x)g_2(x)\in\F_q[x]$, where $g_2(x)$ is a divisor of $x^n+1$. Then the code 
$\mathrm{Plotkin}(\cc_1,\cc_2)$ is permutation-equivalent to the repeated-root cyclic code of
length $2n$ generated by $g_1(x)^2g_2(x)$.
\end{lemma}

\begin{lemma}[Lemmas~8 and~9 of \cite{WSZCD}]\label{lem:plotkin}
Let $\cc$ be a binary linear code of length $n$.
(i) If $\cc$ is dual-containing, then
$\cc_1^{P}=\mathrm{Plotkin}(\cc,\cc^{\perp})=\{(\mathbf u\mid\mathbf u+\mathbf v):\mathbf u\in\cc,\
\mathbf v\in\cc^{\perp}\}$ is self-dual with parameters $[2n,\,n,\,\min\{d(\cc^{\perp}),\,2d(\cc)\}]$.
(ii) If $\cc$ is self-orthogonal, then
$\cc_2^{P}=\mathrm{Plotkin}(\cc^{\perp},\cc)=\{(\mathbf u\mid\mathbf u+\mathbf v):\mathbf u\in\cc^{\perp},\
\mathbf v\in\cc\}$ is self-dual with parameters $[2n,\,n,\,\min\{d(\cc),\,2d(\cc^{\perp})\}]$.
\end{lemma}

\begin{lemma}\label{lem:composite}
Let $\cc$ be a binary cyclic code of odd length $n$ with generator polynomial $g(x)$, check
polynomial $h(x)$ and defining set $\T(\cc)$. Then
\begin{enumerate}
  \item[(i)] $\cc$ is self-orthogonal if and only if $h^{*}\mid g$, and $\cc$ is dual-containing if and
only if $g\mid h^{*}$;
  \item[(ii)] the cyclic code $\cc'$ of length $2n$ with generator polynomial $g(x)h^{*}(x)$ is a
well-defined self-dual $[2n,n]$ code, and
    \[
    d(\mathcal{C}') = 
    \begin{cases} 
    \min\{d(\mathcal{C}), 2d(\mathcal{C}^\perp)\} & \text{if } \mathcal{C} \text{ is self-orthogonal;} \\
    \min\{d(\mathcal{C}^\perp), 2d(\mathcal{C})\} & \text{if } \mathcal{C} \text{ is dual-containing.}
    \end{cases}
    \]
\end{enumerate}
\end{lemma}

\begin{proof}
(i) is the standard description of the dual of a cyclic code: the dual of the code generated by \(g\) is generated by \(h^*\); see Theorem~4.4.9 of \cite{HP}.

(ii) The construction of the cyclic code \(\mathcal{C}'\) of length \(2n\) with generator polynomial \(g(x)h^*(x)\) originates from Theorems~18, 26, 34 and 39 of \cite{WSZCD}, which established its self-duality and provided explicit distance lower bounds for specific cases (e.g., \([2n, n, \ge 2^{\frac{m}{2}} + 2^{\frac{m}{2}-1}]\) in Theorem~26 of \cite{WSZCD}). Here we provide the general proof for any such code.

First, we prove that \(\mathcal{C}'\) is self-dual when \(\mathcal{C}\) is self-orthogonal (the dual-containing case is analogous). Let \(x^{2n}-1=\prod_{a=0}^{n-1}(x-\alpha^a)^2\) and \(g(x)h^{*}(x)=\prod_{a=0}^{n-1}(x-\alpha^a)^{e_a}\), where
\[
e_a=[a\in\T(\cc)]+[n-a\notin\T(\cc)].
\]
Since \(\mathcal{C}\) is self-orthogonal, (i) implies \(h^*\mid g\). This guarantees \(e_a \le 2\), hence \(gh^* \mid x^{2n} - 1\) and \(\dim \cc' = 2n - \deg(gh^*) = n\). Furthermore, applying the defining-set description of the dual in Theorem~4.4.9 of \cite{HP} factor by factor to the repeated factorization, the dual code has root multiplicities \(2 - e_{n-a}\), and \(e_a + e_{n-a} = 2\) holds for every \(a\). Thus, \(\cc'\) has the same roots with the same multiplicities as its dual, proving it is self-dual.

Second, we derive the minimum distance. Assume $\mathcal{C}$ is self-orthogonal. By (i), $h^*\mid g$. Applying Lemma~\ref{lem:vl} with $\cc_1=\cc^\perp$ (generator $g_1=h^*$) and $\cc_2=\cc$ (generator \(g=g_1 g_2\) with \(g_2=\frac{g}{h^*}\)) shows that \(\mathrm{Plotkin}(\cc^\perp, \cc)\) is permutation-equivalent to \(\cc'\). The distance formula \(d(\mathcal{C}')=\min\{d(\mathcal{C}), 2d(\mathcal{C}^\perp)\}\) then follows from Lemma~\ref{lem:plotkin}. The proof for the dual-containing case (yielding \(d(\mathcal{C}')=\min\{d(\mathcal{C}^\perp), 2d(\mathcal{C})\}\)) is identical.
\end{proof}

\begin{remark}
For length $N=2n$ we compare minimum distances with the square-root benchmark
$\lceil\sqrt{2n}\,\rceil$, exactly as in \cite{WSZCD}; see also \cite{CD}, where the first infinite family of
self-dual binary cyclic codes attaining the square-root bound was constructed.
\end{remark}

\begin{lemma}[The generalized Hartmann--Tzeng bound; see \cite{CR,HT}]\label{lem:ht}
Let $\cc$ be a binary cyclic code of length $n$ with defining set $\T(\cc)$. If
$N=\{b+i_1c_1+i_2c_2:0\le i_1\le s_1,\,0\le i_2\le s_2\}\subseteq\T(\cc)$ with
$\gcd(n,c_1)=1$ and $\gcd(n,c_2)<2+s_1$, then $d(\cc)\ge 2+s_1+s_2$.
\end{lemma}

We shall also use the BCH bound (if $\T(\cc)$ contains $\delta-1$ consecutive integers then
$d(\cc)\ge\delta$), and the following elementary fact.

\begin{lemma}\label{lem:even}
Let $\cc$ be a binary cyclic code of length $n$ with generator polynomial $g(x)$ and defining set $\T(\cc)$. If $0\in\T(\cc)$, then $x-1\mid g(x)$ and every codeword of $\cc$ has even Hamming weight.
\end{lemma}

\begin{proof}
The condition $0\in\T(\cc)$ means that $\alpha^0=1$ is a root of $g$, i.e. $x-1\mid g(x)$. Writing a codeword as $c(x)=g(x)f(x)$ gives $c(1)=g(1)f(1)=0$. That is, the sum of the coordinates of $\mathbf c$ is $0$ in $\F_2$, hence, $\wt(\mathbf c)$ is even.
\end{proof}

\subsection{Low-degree polynomial sums}
Reed--Muller duality is based on the vanishing of sums of low-degree Boolean polynomials;
see Section~1.10 of \cite{HP} and Chapter~13 of \cite{MS}. We record below the field-valued form needed for the
Mattson--Solomon transform in Section~\ref{sec:familyA}. We first record the standard
Reed--Muller facts, then the underlying vanishing criterion and its application to fibres of linear maps.

\begin{lemma}[Section~1.10 of \cite{HP} and Chapter~13 of \cite{MS}]\label{lem:rm}
Let $m\ge1$, $0\le r<m$ and $f:\F_{2^m}\rightarrow\F_2$. Define
\[
\mathrm{RM}(r,m)
=\left\{(f(\beta))_{\beta\in\F_{2^m}}:\deg f\le r\right\}.
\]
Then
\begin{enumerate}
  \item[(i)] $\mathrm{RM}(r,m)^{\perp}=\mathrm{RM}(m-r-1,m)$;
  \item[(ii)] $d(\mathrm{RM}(r,m))=2^{m-r}$;
  \item[(iii)] after deleting the zero evaluation point, the resulting cyclic code has
  defining set $\{a\in\Z_n:\ a\neq0,\ \wtwo(\bar a)\le m-1-r\}$.
\end{enumerate}
\end{lemma}

\begin{lemma}\label{lem:boolsum1}
Let $m\ge 2$, let $P:\F_{2^m}\to\F_2$ be a Boolean polynomial of algebraic degree at most
$m-1$ in the coordinates $\beta^{2^0},\dots,\beta^{2^{m-1}}$. Then
$\sum_{\beta\in\F_{2^m}}P(\beta)=0$.
\end{lemma}

\begin{proof}
By linearity, we only need to consider a monomial \(P(\beta) = \prod_{i\in E} \beta^{2^i}\) with \(E \subseteq \{0,1,\dots,m-1\}\) and \(|E| \le m - 1\). Since the coordinates \(\{\beta^{2^i}\}_{i\in E}\) are linearly independent, fixing their values leaves exactly \(m - |E|\) degrees of freedom. Hence, \(P(\beta)\) takes the value 1 exactly \(2^{m-|E|}\) times. Because \(|E| \le m - 1\), we have \(m - |E| \ge 1\), so \(2^{m-|E|}\) is an even number. Summing 1 over an even number of elements in \(\mathbb{F}_2\) yields 0. Hence, \(\sum_{\beta\in\mathbb{F}_{2^m}}P(\beta)=0\).
\end{proof}

\begin{lemma}\label{lem:boolsum2}
If $\phi:\F_{2^m}\to\F_2^{r}$ is an $\F_2$-linear map and $b\in\F_2^{r}$, then 
   \begin{enumerate}
        \item $\mathbf 1_{\phi^{-1}(b)}$ has algebraic degree $\leq r$ ($=r$ while the coordinates of $\phi$ are linearly independent);
        \item $\sum_{\beta}\mathbf 1_{\phi^{-1}(b)}(\beta)\beta^{a}=0$ for $\forall a:\wtwo(\bar a)\le m-1-r$.
   \end{enumerate}
\end{lemma}

\begin{proof}
Choose linear coordinates $L_1,\dots,L_r$ of $\phi$ such that
$\ker\phi=\bigcap_j\ker L_j$. Then the indicator of the fibre is
\begin{eqnarray}
\mathbf1_{\phi^{-1}(b)}(\beta)=\prod_{j=1}^{r}\bigl(1+b_j+L_j(\beta)\bigr)
\end{eqnarray}
which is a product of $r$ linear polynomials and therefore has degree at most $r$;
the degree equals $r$ when the coordinates of $\phi$ are linearly independent.

Multiplying by $\beta^{a}=\prod_{s:\,a_s=1}\beta^{2^{s}}$ raises the degree to at most
$r+\wtwo(\bar a)$. If $\wtwo(\bar a)\le m-1-r$, the total degree is at most $m-1$,
and the second conclusion follows from Lemma~\ref{lem:boolsum1}.
\end{proof}

\section{Improved analysis of Construction (C2)}\label{sec:familyA}

Throughout this section let $m\ge 8$ be even and $n=2^m-1$. For parameters
$t_i\in\{2,3,\dots,\frac{m}{2}-2\}$, $1\le i\le l$, define the auxiliary elements
\[
g_i=2^{\frac{m}{2}-1}+2^{\frac{m}{2}+t_i-1}-1
\]
and let
\[
B_l=\bigcup_{i=1}^{l}C_{g_i},
\]
where $C_{g_i}$ is the $2$-cyclotomic coset of $g_i$ modulo $n$ (see Section~\ref{sec:prelim}).
Let $\cc$ be the binary cyclic code of length $n$ with defining set
\[
\T(\cc)=\{\,a\in\Z_n:\wtwo(\bar a)\le \frac{m}{2}\,\}\setminus B_l .
\]
This is Construction (C2). By Lemma~21 of \cite{WSZCD}, $\cc$ is self-orthogonal and $d(\cc)\ge 2^{\frac{m}{2}}+2^{\frac{m}{2}-1}$. We prove that for $t_i\ge 2$ the minimum distance of $\cc$ is exactly $2^{\frac{m}{2}+1}$.

We now study the connection between the Reed-Muller code and Construction (C2). Let $\rho=\frac{m}{2}-1$ and recall the binary Reed--Muller code $\mathrm{RM}(\rho,m)$ from Lemma~\ref{lem:rm}. Deleting the zero evaluation point gives a punctured Reed--Muller code, which we denote by $R_\rho$. By parts (i) and (iv) of Lemma~\ref{lem:rm}, the defining set of $R_\rho$ is
\begin{align*}
\T(R_\rho)=Z_\rho&=\left\{1\le a\le n-1:\wtwo(\bar a)\le m-1-\rho\right\}\\
&=\left\{1\le a\le n-1:\wtwo(\bar a)\le \frac{m}{2}\right\}.
\end{align*}
Multiplication by $2$ permutes the binary digits of an $m$-bit representative, so
$\wtwo(\overline{g_i2^s\bmod n})=\wtwo(\overline{g_i})=\frac{m}{2}$ for every $s$;
indeed, with $u=\frac m2$,
\[
g_i=2^{u+t_i-1}+\sum_{j=0}^{u-2}2^j,
\]
which has exactly the $u$ nonzero bit positions $0,1,\ldots,u-2$ and $u+t_i-1$.
Hence $B_l\subseteq Z_\rho=\T(R_\rho)$. Since the defining set of $\cc$ is
\[
\T(\cc)=(Z_\rho\cup\{0\})\setminus B_l,
\]
the zero at $0$ forces every codeword of $\cc$ to be even according to Lemma~\ref{lem:even}. Thus $\cc$ contains the even subcode $R_\rho^{\mathrm{even}}=R_\rho\cap\{\mathbf c:\sum_j c_j=0\}$, whose defining set is $Z_\rho\cup\{0\}$. Removing $B_l$ from the defining set of this even subcode yields further codewords, so $R_\rho^{\mathrm{even}}\subseteq\cc$. In particular, the even minimum-weight word of the punctured Reed--Muller code constructed below belongs to $\cc$. Moreover, $R_\rho^{\mathrm{even}}=\cc$ exactly when $l=0$.
Thus the even minimum-weight word of the
punctured Reed--Muller code constructed below is also a word of $\cc$; this is the source of the
construction in Lemma~\ref{lem:A2}. We verify its vanishing conditions directly
so that the argument remains self-contained.

\begin{lemma}\label{lem:A1}
For $t_i\in\{2,3,\dots,\frac{m}{2}-2\}$ and every integer $r\ge 0$,
\[
g_i2^r \bmod n\;\ge\; 2^{\frac{m}{2}-1}+2^{\frac{m}{2}+1}-1\;>\;2^{\frac{m}{2}+1}-2 .
\]
In particular $B_l\cap[0,2^{\frac{m}{2}+1}-2]=\emptyset$, hence
$[0,2^{\frac{m}{2}+1}-2]\subseteq\T(\cc)$ and, $d(\cc)\ge 2^{\frac{m}{2}+1}$ by the BCH bound.
\end{lemma}

\begin{proof}
Since $2^m\equiv1\pmod n$, we may replace $r$ by its residue modulo $m$ and assume $0\le r\le m-1$. We have $g_i2^r=2^{\frac{m}{2}-1+r}+2^{\frac{m}{2}+t_i-1+r}-2^r$. If $r\le \frac{m}{2}-t_i$, then
\begin{align*}
g_i2^r &\le g_i2^{\frac{m}{2}-t_i}\\
&=2^{m-t_i}+2^{m-1}-2^{\frac{m}{2}-t_i}<2^m-1=n,
\end{align*}
so there is no wrap-around and
$g_i2^r\bmod n=g_i2^r\ge g_i\ge 2^{\frac{m}{2}-1}+2^{\frac{m}{2}+1}-1$. If
$\frac{m}{2}-t_i+1\le r\le \frac{m}{2}-1$, then $2^{\frac{m}{2}+t_i-1+r}\equiv 2^{t_i-1+r-\frac{m}{2}}\pmod n$, the other
two terms do not wrap around, and the residue is
\begin{align*}
2^{\frac{m}{2}-1+r}+2^{t_i-1+r-\frac{m}{2}}-2^r
&\ge 2^{m-t_i}+1-2^{\frac{m}{2}-1}\\
&\ge 2^{\frac{m}{2}+2}+1-2^{\frac{m}{2}-1}\\
&=7\cdot2^{\frac{m}{2}-1}+1\\
&\ge 5\cdot2^{\frac{m}{2}-1}-1\\
&=2^{\frac{m}{2}-1}+2^{\frac{m}{2}+1}-1,
\end{align*}
where the middle inequality uses $t_i\le\frac{m}{2}-2$, and the final
lower bound holds for $m\ge8$.
If $r=\frac{m}{2}$, the second large term wraps around while the first does not, so the residue is
\[ 2^{m-1}+2^{t_i-1}-2^{\frac{m}{2}}\ge 2^{m-1}-2^{\frac{m}{2}}
\ge 2^{\frac{m}{2}-1}+2^{\frac{m}{2}+1}-1 \]
for $m\ge8$. If $r>\frac{m}{2}$, then both large terms wrap around and the residue is
\[ n+2^{r-\frac{m}{2}-1}+2^{t_i-1+r-\frac{m}{2}}-2^r\ge n-2^{m-1}=2^{m-1}-1 \]
which is at least $2^{\frac{m}{2}-1}+2^{\frac{m}{2}+1}-1$ for $m\ge 8$.
In all four cases the residue exceeds $2^{\frac{m}{2}+1}-2$. The remaining claims follow because
$\{0\le a\le n-1:\wtwo(\bar a)\le \frac{m}{2}\}\supseteq[0,2^{\frac{m}{2}+1}-2]$.
\end{proof}

\begin{lemma}\label{lem:A2}
$d(\cc)=2^{\frac{m}{2}+1}$.
\end{lemma}

\begin{proof}
By Lemma~\ref{lem:A1}, it remains to exhibit a codeword of weight
\(2^{\frac{m}{2}+1}\). The choice of this word is suggested by the punctured Reed--Muller
subcode described above. Let \(u=\frac m2\). To satisfy all defining-set conditions
in \(\T(\cc)\), it is enough to choose a polynomial \(f\) of degree at most \(u-1\);
then \(f(\beta)\beta^a\) has degree at most \(u-1+\wtwo(\bar a)\le m-1\) for
every \(a\in\T(\cc)\).

\textbf{Step 1: Construction of a codeword.}

Let \(\{\theta_i\}_{0\le i\le m-1}\) be the trace-dual basis of
\(\{1,\alpha,\dots,\alpha^{m-1}\}\) in \(\F_{2^m}\), so that
\(\mathrm{Tr}(\theta_i\alpha^j)=\delta_{ij}\) for the Kronecker symbol \(\delta_{ij}\).
The linear forms \(L_i(\beta)=\mathrm{Tr}(\theta_i\beta)\), \(0\le i\le m-1\), are
independent. Set
\[
f(\beta)=\prod_{i=0}^{\frac{m}{2}-2}\mathrm{Tr}(\theta_i\beta),
\]
which has algebraic degree \(u-1=\frac{m}{2}-1\). Define the vector
\(\mathbf c=(c_0,\dots,c_{n-1})\in\F_2^n\) by \(c_j=f(\alpha^j)\), and let
\(c(x)=\sum_{j=0}^{n-1}c_jx^j\). Thus \(\mathbf c\) is the evaluation of the
standard product-type minimum-weight Reed--Muller polynomial at the nonzero points
\(\alpha^j\), \(0\le j\le n-1\).

\textbf{Step 2: Verification that \(\mathbf c \in \cc\).}
For any \(0\le a\le n-1\), we compute the Mattson--Solomon transform:
\[
c(\alpha^a)=\sum_{j=0}^{n-1}f(\alpha^j)\alpha^{aj}
=\sum_{\beta\in\F_{2^m}^{*}}f(\beta)\beta^{a}
=\sum_{\beta\in\F_{2^m}}f(\beta)\beta^{a},
\]
where the last equality holds because \(f(0)=0\). 

Under the identification \(j\leftrightarrow\beta=\alpha^j\), the frequency \(a\) acts through the product
\[
\beta^{a}=\prod_{s:\,a_s=1}\beta^{2^{s}},
\]
where $a_s\in\{0,1\}$ is the $s$-th binary digit of $a=\sum_{s=0}^{m-1}a_s2^s$.
Each \(\beta^{2^s}\), viewed as a function of the $\F_2$-coordinates of \(\beta\), is
an $\F_2$-linear form. Hence \(\beta^a\), in its reduced multilinear polynomial
representation, has total degree \(\wtwo(\bar a)\). The function
\[
P_a(\beta)=f(\beta)\beta^a
\]
is an $\F_{2^m}$-valued polynomial in the $\F_2$-coordinates of \(\beta\) of total
degree at most
\[
(u-1)+\wtwo(\bar a).
\]
For \(a\in\T(\cc)\), we have \(\wtwo(\bar a)\le u=\frac m2\), so this degree
is at most \(m-1\). Lemma~\ref{lem:boolsum1} now gives
\(c(\alpha^a)=0\) for every \(a\in\T(\cc)\). This is precisely the direct form of
the Reed--Muller vanishing criterion; equivalently, \(\mathbf c\) belongs to the
punctured Reed--Muller subcode contained in \(\cc\). Hence \(\mathbf c\in\cc\).

\textbf{Step 3: Computing the weight.}
Finally, we evaluate the weight of \(\mathbf c\):
\begin{align*}
\wt(\mathbf c)&=\#\{\beta\in\F_{2^m}^{*}:f(\beta)=1\}\\
&=\#\{\beta:\mathrm{Tr}(\theta_i\beta)=1\ \text{for}\ 0\le i\le \frac{m}{2}-2\}.
\end{align*}
The linear map \(\beta\mapsto(\mathrm{Tr}(\theta_i\beta))_{0\le i\le \frac{m}{2}-2}\) is surjective. Its kernel has dimension \(m-(\frac{m}{2}-1)=\frac{m}{2}+1\), so each fibre has size \(2^{\frac{m}{2}+1}\). Since \(0\) lies in the zero fibre, the all-one fibre is contained in \(\F_{2^m}^{*}\); we obtain
\[
\wt(\mathbf c)=2^{\frac{m}{2}+1}.
\]
Thus \(d(\cc)\le 2^{\frac{m}{2}+1}\); together with Lemma~\ref{lem:A1} we conclude \(d(\cc)=2^{\frac{m}{2}+1}\).
\end{proof}

\begin{lemma}\label{lem:A3}
$d(\cc^{\perp})=2^{\frac{m}{2}}-1$.
\end{lemma}

\begin{proof}
\textbf{Step 1: The lower bound.} 
By Lemma~\ref{lem:dual},
\begin{align*}
\T(\cc^{\perp})&=\Z_n\setminus\T(\cc)^{-1}\\
&=\{1\le a\le n-1:\wtwo(\bar a)\le \frac{m}{2}-1\}\cup B_l^{-1},
\end{align*}
where $B_l^{-1}=\{n-b:b\in B_l\}$. Since $\wtwo(\bar a)\le \frac{m}{2}-1$ for every $a\le 2^{\frac{m}{2}}-2$ (indeed $\wtwo(\overline{2^{\frac{m}{2}}-2})=\frac{m}{2}-1$), we have $[1,2^{\frac{m}{2}}-2]\subseteq\T(\cc^{\perp})$. Thus, the BCH bound gives $d(\cc^{\perp})\ge 2^{\frac{m}{2}}-1$.

\textbf{Step 2: Construction of a codeword.}
For the reverse inequality, let $u:=\frac m2$ and recall the second vanishing mechanism
in Lemma~\ref{lem:boolsum2}: the indicator of a fibre of a rank-$u$ linear map is
a polynomial of degree $u$. The first part of $\T(\cc^{\perp})$ consists exactly
of the frequencies of weight at most $u-1$, so we take the rank-$u$ map whose
kernel is the subfield $\F_{2^u}$. Among the nonzero evaluation points, its
indicator is supported on $\F_{2^u}^{*}$ and
gives the standard subfield-indicator word of weight $2^u-1$; see Section~3.8 of \cite{HP} for trace and subfield subcodes.
Let $\F_{2^u}$ be the subfield of $\F_{2^m}$, and define
$\mathbf c=(c_0,\dots,c_{n-1})\in\F_2^n$ by $c_j=1$ if and only if
$\alpha^j\in\F_{2^u}^{*}$.
Since $\alpha^j\in\F_{2^u}$ if and only if $\alpha^{j(2^u-1)}=1$, i.e.\ $n\mid j(2^u-1)$, which is equivalent to $(2^u+1)\mid j$, we have
\[
\wt(\mathbf c)=2^u-1=2^{\frac{m}{2}}-1.
\]

Notice that this word is odd. This is consistent with \(\mathbf c\in\cc^{\perp}\): since \(0\in\T(\cc)\), the formula in Step~1 gives \(0\notin\T(\cc^{\perp})\), so \(\cc^{\perp}\) is not required to consist only of even-weight words.

\textbf{Step 3: Verification of \(\mathbf c \in \cc^\perp\).}
For any $a$,
\[
c(\alpha^a)=\sum_{j=0}^{n-1}c_j\alpha^{aj}=\sum_{\beta\in\F_{2^u}^{*}}\beta^{a}.
\]
For the first alternative in $\T(\cc^{\perp})$, the subfield $\F_{2^u}$ is an $\F_2$-linear subspace of codimension $u$ and hence the kernel of an $\F_2$-linear map of rank $u$. Lemma~\ref{lem:boolsum2}(ii) therefore gives
\[ \sum_{\beta\in\F_{2^u}}\beta^{a}=0 \quad\text{whenever }\wtwo(\bar a)\le u-1. \]
Since $0^a=0$ for $a\ge1$, this implies $c(\alpha^a)=0$ for every $a$ in the first set.

For $a\in B_l^{-1}$, the classical subfield-sum formula \cite{MS} gives
$\sum_{\beta\in\F_{2^u}^{*}}\beta^{a}=0$ for $1\le a\le n-1$ unless
$(2^u-1)\mid a$, in which case the sum equals $2^u-1\equiv1\pmod2$.
It remains to check that no element of $B_l^{-1}$ is divisible by $2^u-1$.
If some $k(2^u-1)$ lay in $B_l^{-1}=\bigcup_i C_{n-g_i}$, then
$k(2^u-1)2^s\equiv n-g_i\pmod n$ for some $i,s$. Reducing modulo
$2^u-1$ (which divides $n$) gives $g_i\equiv0\pmod{2^u-1}$. However,
$g_i\equiv2^{u-1}+2^{t_i-1}-1\pmod{2^u-1}$ lies strictly between $0$ and
$2^u-1$ because $1\le t_i\le u-2$, a contradiction.

Thus $c(\alpha^a)=0$ for all $a\in\T(\cc^{\perp})$, i.e.\ $\mathbf c\in\cc^{\perp}$.

Since we found a codeword in $\cc^\perp$ with weight \(2^{\frac{m}{2}}-1\), we have $d(\cc^{\perp})\le 2^{\frac{m}{2}}-1$. Together with the lower bound from Step 1, equality holds.
\end{proof}

\begin{theorem}\label{thm:A}
Let $m\ge 8$ be even, $n=2^m-1$, and let $\cc$ be the binary cyclic code of length $n$ with
defining set
\begin{align*}
\T(\cc)&=\{\,a\in\Z_n:\wtwo(\bar a)\le \frac{m}{2}\,\}\setminus B_l,\\
B_l&=\bigcup_{i=1}^{l}C_{g_i},\qquad g_i=2^{\frac{m}{2}-1}+2^{\frac{m}{2}+t_i-1}-1,
\end{align*}
with $1\le l\le \frac{m}{2}-3$ and pairwise distinct $t_i\in\{2,3,\dots,\frac{m}{2}-2\}$. Then $\cc$ is
self-orthogonal with $d(\cc)=2^{\frac{m}{2}+1}$ and $d(\cc^{\perp})=2^{\frac{m}{2}}-1$ exactly, and the
self-dual binary cyclic code $\cc'$ of length $2n$ with generator polynomial
$g(x)h^{*}(x)$ has parameters
\[
[2^{m+1}-2,\;2^m-1,\;2^{\frac{m}{2}+1}-2].
\]
\end{theorem}

\begin{proof}
$\cc$ is self-orthogonal by Lemma~21 of \cite{WSZCD}; $d(\cc')=\min\{d(\cc),2d(\cc^{\perp})\}=\min\{2^{\frac{m}{2}+1},\,2(2^{\frac{m}{2}}-1)\}=2^{\frac{m}{2}+1}-2$ by Lemmas~\ref{lem:A2}, \ref{lem:A3} and \ref{lem:composite}.
\end{proof}

\begin{remark}
For the same codes, Theorem~26 of \cite{WSZCD} only claims $d(\cc')\ge 2^{\frac{m}{2}}+2^{\frac{m}{2}-1}$. The
improvement of Theorem~\ref{thm:A} is
$(2^{\frac{m}{2}+1}-2)-(2^{\frac{m}{2}}+2^{\frac{m}{2}-1})=2^{\frac{m}{2}-1}-2$ (see Table~\ref{tab:A}).
\begin{table}[t]
\centering
\caption{Exact minimum distances $d(\cc')$ in Theorem~\ref{thm:A} versus
Theorem~26 of \cite{WSZCD}.}
\label{tab:A}
\begin{tabular}{cccc}
\toprule
$m$ & Thm~26 of \cite{WSZCD} & Thm~\ref{thm:A} & $\lceil\sqrt{2n}\,\rceil$\\
\midrule
$8$ & $24$ & $30$ & $23$\\
$10$ & $48$ & $62$ & $46$\\
$12$ & $96$ & $126$ & $91$\\
\bottomrule
\end{tabular}
\end{table}
The same arguments applied to the case $l=0$, i.e.\ to Construction (C1) of \cite{WSZCD}, show that
also $d(\cc)=2^{\frac{m}{2}+1}$, $d(\cc^{\perp})=2^{\frac{m}{2}}-1$ and $d(\cc')=2^{\frac{m}{2}+1}-2$ exactly there;
hence the bound of Theorem~18 of \cite{WSZCD} is in fact exact, and the improvement of
Theorem~\ref{thm:A} concerns the refined, larger family (C2).
For $m=6$ the only admissible parameter is $t_1=1$ (the case excluded from
Theorem~\ref{thm:A}), and complete enumeration shows that $d(\cc)=16=2^{\frac{m}{2}+1}$ exactly
also holds there; we conjecture that $d(\cc)=2^{\frac{m}{2}+1}$ for \emph{all} admissible parameters
$t_i\ge 1$, so that Theorem~\ref{thm:A} should remain valid without the restriction
$t_i\ge 2$. We note that the exact value $d(\cc^{\perp})=2^{\frac{m}{2}}-1$ of Lemma~\ref{lem:A3}
holds for $t_i\ge 1$ as well, since the proof only uses $t_i\le \frac{m}{2}-2$; consequently, if the
conjecture on $d(\cc)$ holds, then $d(\cc')=2^{\frac{m}{2}+1}-2$ exactly for all admissible $t_i$.
The exactness statement is new: Theorem~26 of \cite{WSZCD} only gives $d(\cc')\ge 2^{\frac{m}{2}}+2^{\frac{m}{2}-1}$,
and the exact values of $d(\cc)$ and $d(\cc^{\perp})$ do not appear in \cite{WSZCD}.
\end{remark}

\section{Sharper bounds for the BCH-based constructions with odd $m$}\label{sec:oddm}

Throughout this section let $m\ge 7$ be odd and $n=2^m-1$. We sharpen the analysis of two
families of dual-containing narrow-sense primitive BCH codes used in the composite
construction of \cite{WSZCD}; the codes themselves are covered by Theorem~39 of \cite{WSZCD}, and it is the
\emph{bounds} that are improved. We present two choices of $\delta$: a basic one, which yields a uniform lower
bound for all odd $m\ge 7$, and an improved one, which yields substantially larger lower
bounds for $m=13,15$. (The small instance $m=5$, which yields the optimal self-dual
code $[62,31,10]$, is treated in Section~\ref{sec:exact}.)

\subsection{The basic BCH family: $\delta=2^{\frac{m-1}{2}}+2$}\label{sec:basicC}

Throughout this subsection let $m\ge 7$ be odd and $n=2^m-1$. For an even integer $\delta$
with $2\le\delta\le n-1$, let $\cc_\delta$ be the narrow-sense primitive BCH code of length
$n$ and designed distance $\delta$; its defining set is
\[
\T(\cc_{\delta})=\bigcup_{b=1}^{\delta-1}C_b .
\]

\begin{lemma}\label{lem:BC1}
For odd $m\ge 7$, the BCH code $\cc_\delta$ with $\delta=2^{\frac{m-1}{2}}+2$ is dual-containing.
\end{lemma}

\begin{proof}
By Lemma~\ref{lem:dual}, we only need to consider that $C_a\ne C_{n-b}$ for all
$1\le a,b\le\delta-1$, i.e.\ that the equation
\begin{equation}\label{eq:bdc}
a2^t+b=jn
\end{equation}
has no integer solution with $1\le a,b\le \delta-1=2^{\frac{m-1}{2}}+1$, $t\ge 0$ and $j\ge 1$.

Since $2^m\equiv 1\pmod n$ we may assume $0\le t\le m-1$. From Equation~\eqref{eq:bdc},
$jn\le(\delta-1)2^{m-1}+(\delta-1)<\delta 2^{m-1}$, so
$j<\delta \frac{2^{m-1}}{2^m-1}<\frac{\delta}{2}+1$, hence $1\le j\le\delta-1$. 
Reducing $a2^t=j2^m-(j+b)$ modulo $2^t$ gives
\begin{equation}\label{eq:bdc2}
2^t\mid j+b\le 2\delta-2=2^{\frac{m+1}{2}}+2<2^{\frac{m+3}{2}},
\end{equation}
so $t\le\frac{m+1}{2}$. On the other hand, Equation~\eqref{eq:bdc} yields $a=j2^{m-t}-\frac{j+b}{2^t}$ and hence
\[
j2^{m-t}=a+\frac{j+b}{2^t}\le(\delta-1)+(j+b)\le 3\delta-3<2^{\frac{m+3}{2}},
\]
so $t\ge\frac{m-1}{2}$. Thus $t\in\{\frac{m-1}{2},\frac{m+1}{2}\}$. 
\begin{enumerate}
  \item \textbf{Case1 $t=\frac{m+1}{2}$.} By Equation~\eqref{eq:bdc2}, we have $j+b=2^{\frac{m+1}{2}}$, so $b=2^{\frac{m+1}{2}}-j$ and $a=j2^{\frac{m-1}{2}}-1$. We consider three subcases for $j$:
      \begin{itemize}
        \item If $j\le 2^{\frac{m-1}{2}}-2$ then $b\ge 2^{\frac{m-1}{2}}+2>\delta-1$;
        \item If $j=2^{\frac{m-1}{2}}-1$ then $b=\delta-1$ but $a=2^{m-1}-2^{\frac{m-1}{2}}-1>\delta-1$;
        \item If $j\ge 2^{\frac{m-1}{2}}$ then $a\ge 2^{m-1}-1>\delta-1$.
      \end{itemize}
      All subcases lead to a contradiction.
  \item \textbf{Case2 $t=\frac{m-1}{2}$.} By Equation~\eqref{eq:bdc2}, we have $j+b=2^{\frac{m-1}{2}}u$ with $u\in\{1,2\}$. Then $a=j2^{\frac{m+1}{2}}-u\ge 2^{\frac{m+1}{2}}-2>\delta-1$, which is again impossible.
\end{enumerate}
Hence Equation~\eqref{eq:bdc} has no solution and $\cc_\delta$ is dual-containing.
\end{proof}

\begin{lemma}\label{lem:C2}
For every even integer $\delta$ with $2\le\delta\le n-1$, $d(\cc_{\delta})\ge\delta+1$.
\end{lemma}

\begin{proof}
For $1\le b\le\delta-1$ we have $C_b\subseteq\T(\cc_\delta)$, and for even $\delta$ we have
$\delta=2\cdot(\frac{\delta}{2})\in C_{\frac{\delta}{2}}$ with $\frac{\delta}{2}\le\delta-1$; hence
$[1,\delta]\subseteq\T(\cc_\delta)$ and the BCH bound gives $d(\cc_\delta)\ge\delta+1$.
\end{proof}

\begin{lemma}[Theorem~38 of \cite{WSZCD}]\label{lem:BC2}
Let $m$ be odd and let $2^{\frac{m+1}{2}}-4s-5<\delta\le 2^{\frac{m+1}{2}}-4s-1$ with
$0\le s\le 2^{\frac{m-5}{2}}-1$. Then $d(\cc_{\delta}^{\perp})\ge 2^{\frac{m+1}{2}}+s+[s\text{ odd}]$.
\end{lemma}

\begin{theorem}\label{thm:BC}
Let $m\ge 7$ be odd, $n=2^m-1$, and $\delta=2^{\frac{m-1}{2}}+2$. Then the self-dual binary cyclic
code $\cc'$ of length $2n$ obtained from the BCH code $\cc_\delta$ satisfies
\[
d(\cc')\ge\min\{\,2\delta+2,\;2^{\frac{m+1}{2}}+s+[s\text{ odd}]\,\},
\]
where $s=\big\lceil\frac{2^{\frac{m-1}{2}}-7}{4}\big\rceil$. In particular,
\[
d(\cc')\ge
\begin{cases}
2^{\frac{m+1}{2}}+6, & m\ge 11,\\
36, & m=9,\\
18, & m=7.
\end{cases}
\]
\end{theorem}

\begin{proof}
By Lemma~\ref{lem:BC1}, $\cc_\delta$ is dual-containing, and by Lemma~\ref{lem:C2},
$2d(\cc_\delta)\ge 2\delta+2$. 
Define $s=\lceil\frac{2^{\frac{m-1}{2}}-7}{4}\rceil$. For \(m\ge 7\), it is straightforward to verify that
\begin{eqnarray*}
2^{\frac{m+1}{2}}-4s-5<\delta\le 2^{\frac{m+1}{2}}-4s-1
\end{eqnarray*}
and $s\le 2^{\frac{m-5}{2}}-1$. Applying Lemma~\ref{lem:BC2} with this $s$, we obtain $d(\cc_\delta^{\perp})\ge 2^{\frac{m+1}{2}}+s+[s\text{ odd}]$. 
By Lemma~\ref{lem:composite}, $d(\cc')=\min\{d(\cc_\delta^{\perp}),2d(\cc_\delta)\}\ge
\min\{2^{\frac{m+1}{2}}+s+[s\text{ odd}],\,2\delta+2\}$. 
We consider two cases for \(m\):
\begin{itemize}
    \item \textbf{For $m\ge 11$}: We have $s\ge 7$ and $2\delta+2=2^{\frac{m+1}{2}}+6\le 2^{\frac{m+1}{2}}+s+[s\text{ odd}]$, so $d(\cc')\ge 2^{\frac{m+1}{2}}+6$.
    \item \textbf{For $m=9$ ($s=3$) and $m=7$ ($s=1$)}: We have $d(\cc')\geq36$ and $d(\cc')\geq18$.
\end{itemize}
\end{proof}

\begin{remark}
For the same $\delta$, Theorem~39 of \cite{WSZCD} gives
$d(\cc')\ge\min\{2\delta,\,2^{\frac{m+1}{2}}+s+[s\text{ odd}]\}$. Since $2\delta=2^{\frac{m+1}{2}}+4$ and
$s+[s\text{ odd}]\ge 7>4$ for $m\ge 11$, their bound equals $2^{\frac{m+1}{2}}+4$, while
Theorem~\ref{thm:BC} gives $2^{\frac{m+1}{2}}+6$: an improvement of $2$. Compared with
Theorem~34 of \cite{WSZCD}, the improvement is $4$ for $m\ge11$. The resulting parameters are collected in
Table~\ref{tab:BC}.
\begin{table}[t]
\centering
\caption{Lower bounds on $d(\cc')$ of Theorem~\ref{thm:BC} versus the bounds attainable from
Theorems~34 and 39 of \cite{WSZCD} at the same $\delta$.}
\label{tab:BC}
\begin{tabular}{cccccc}
\toprule
$m$ & $\delta$ & Thm~\ref{thm:BC} & Thm~39 of \cite{WSZCD} & Thm~34 of \cite{WSZCD} & $\lceil\sqrt{2n}\,\rceil$\\
\midrule
$7$ & $10$ & $18$ & $18$ & --- & $16$\\
$9$ & $18$ & $36$ & $36$ & --- & $32$\\
$11$ & $34$ & $\mathbf{70}$ & $68$ & $66$ & $64$\\
$13$ & $66$ & $\mathbf{134}$ & $132$ & $130$ & $128$\\
$15$ & $130$ & $\mathbf{262}$ & $260$ & $258$ & $256$\\
$17$ & $258$ & $\mathbf{518}$ & $516$ & $514$ & $512$\\
\bottomrule
\end{tabular}
\end{table}
The numerical entries in Table~\ref{tab:BC} were also checked by computer.
Theorem~34 requires $m\ge11$, so its entry for $m=9$ is not applicable.
\end{remark}

\subsection{The improved BCH family: larger designed distance and long arithmetic
progressions}\label{sec:imprC}

Throughout this subsection let $m\ge 11$ be odd and
\[
\delta=2^{\frac{m-1}{2}}+2^{\frac{m-5}{2}},
\]
which is even.

\begin{lemma}\label{lem:C1}
For odd $m\ge 11$, the BCH code $\cc_\delta$ is dual-containing.
\end{lemma}

\begin{proof}
By Lemma~\ref{lem:dual}, we only need to consider that $C_a\ne C_{n-b}$ for all $1\le a,b\le\delta-1$, i.e.\ that the equation
\begin{equation}\label{eq:dc}
a2^t+b=jn
\end{equation}
has no integer solution with $1\le a,b\le\delta-1$, $t\ge 0$ and $j\ge 1$.

Since $2^m\equiv 1\pmod n$ we may assume $0\le t\le m-1$. From Equation~\eqref{eq:dc},
$jn\le(\delta-1)2^{m-1}+(\delta-1)<\delta 2^{m-1}$, so $j<\delta \frac{2^{m-1}}{2^m-1}<\frac{\delta}{2}+1$, hence $1\le j\le\delta-1$. Reducing
$a2^t=j2^m-(j+b)$ modulo $2^t$ gives
\begin{equation}\label{eq:dc2}
2^t\mid j+b\le 2\delta-2=2^{\frac{m+1}{2}}+2^{\frac{m-3}{2}}-2<2^{\frac{m+3}{2}},
\end{equation}
so $t\le\frac{m+1}{2}$. On the other hand, Equation~\eqref{eq:dc} yields $a=j2^{m-t}-\frac{j+b}{2^t}$ and hence
\begin{align*}
j2^{m-t}&=a+\frac{j+b}{2^t}\le(\delta-1)+(j+b)\le 3\delta-3\\
&=\frac{15}{4}2^{\frac{m-1}{2}}-3<2^{\frac{m+3}{2}},
\end{align*}
so $t\ge\frac{m-1}{2}$. Thus $t\in\{\frac{m-1}{2},\frac{m+1}{2}\}$.
\begin{enumerate}
  \item $t=\frac{m+1}{2}$. By Equation~\eqref{eq:dc2}, we have $j+b=2^{\frac{m+1}{2}}$, so $b=2^{\frac{m+1}{2}}-j$ and $a=j2^{\frac{m-1}{2}}-1$. We consider two subcases for $j$:
      \begin{itemize}
        \item If $j=1$ then $b=2^{\frac{m+1}{2}}-1>\delta-1$;
        \item If $j\ge2$ then $a\ge 2^{\frac{m+1}{2}}-1>\delta-1$.
      \end{itemize}
      All subcases lead to a contradiction.
  \item $t=\frac{m-1}{2}$. By Equation~\eqref{eq:dc2}, we have $j+b=2^{\frac{m-1}{2}}u$ with $u\in\{1,2\}$. Then $a=j2^{\frac{m+1}{2}}-u\ge 2^{\frac{m+1}{2}}-2>\delta-1$, which is again impossible.
\end{enumerate}
Hence Equation~\eqref{eq:dc} has no solution and $\cc_\delta$ is dual-containing.
\end{proof}

\begin{lemma}\label{lem:C0}
For odd $m\ge 11$ and $2\le\delta\le 2^{\frac{m+1}{2}}-1$, the interval
$[0,\,2^{\frac{m+1}{2}}-2]$ is contained in $\T(\cc_{\delta}^{\perp})$; in particular
$d(\cc_{\delta}^{\perp})\ge 2^{\frac{m+1}{2}}$.
\end{lemma}

\begin{proof}
We prove by contradiction. Suppose that there exists some $0\le a\le 2^{\frac{m+1}{2}}-2$ such that $n-a\in C_b$ for some $1\le b\le\delta-1$. By definition, $(n-a)2^t\equiv b\pmod n$ for some $0\le t\le m-1$. Since $(n-a)2^t\equiv -a2^t\pmod n$, we obtain the equation
\begin{equation}\label{eq:dc3}
a2^t+b=jn
\end{equation}
for some integer \(j\ge 1\). Let \(s=2^{\frac{m-1}{2}}\), so that \(2^{\frac{m+1}{2}}=2s\) and \(n=2s^2-1\). Since
\begin{align*}
jn&=a2^t+b\le(2s-2)s^2+(2s-2)\\ 
&=2s^3-2s^2+2s-2<2s^3-s=s(2s^2-1)=sn,
\end{align*}
we have \(1\le j\le s-1\). Reducing \(a2^t=j2^m-(j+b)\) modulo \(2^t\) gives \(2^t\mid j+b\). We split the analysis into two cases based on the value of \(j\).

\textbf{Case 1: \(j\ge 2\).}
From Equation~\eqref{eq:dc3}, we have \(a=j2^{m-t}-\frac{j+b}{2^t}\). Since \(a\le 2^{\frac{m+1}{2}}-2=2s-2\), it follows that
\begin{align*}
j2^{m-t}&\le 2s-2+\frac{j+b}{2^t}\le 2s+j+b-2\\
&<2s+j+\delta-2.
\end{align*}
\begin{enumerate}
  \item If \(t\le\frac{m-1}{2}\), then \(j2^{m-t}\geq j2^{\frac{m+1}{2}}=2sj\). Hence
\[
2sj<2s+j+\delta-2\le 4s+j-3,
\]
where the last inequality uses \(\delta\le 2^{\frac{m+1}{2}}-1=2s-1\). Rearranging gives
\[
j(2s-1)<4s-3,
\]
which is impossible for \(j\ge2\).
  \item If \(t\ge\frac{m+1}{2}\), we have
  \[
j+b\le(s-1)+(2s-2)=3s-3<4s=2^{\frac{m+3}{2}}.
\]
Since \(2^t\mid j+b\) and \(t\ge\frac{m+1}{2}\), that above forces
\[
t=\frac{m+1}{2}.
\]
Consequently, we have $2s\mid(j+b)\leq4s$, so \(j+b=2s\). Equation~\eqref{eq:dc3} then gives
\[
a=j2^{m-\frac{m+1}{2}}-1=js-1\ge 2s-1>2s-2,
\]
contradicting \(a\le 2^{\frac{m+1}{2}}-2\).
\end{enumerate}

\textbf{Case 2: \(j=1\).}
Equation \eqref{eq:dc3} becomes \(a2^t=n-b\), so \(2^t\mid n-b=2s^2-(b+1)\). Since \(t\le m-1\), we have \(2^t\mid 2s^2\), and therefore \(2^t\mid b+1\). If \(t\le\frac{m-1}{2}\), then
\begin{align*}
a2^t&\le(2s-2)s=2s^2-2s\\
&<2s^2-2s+1=n-(2s-2)\le n-b,
\end{align*}
where the last inequality uses \(b\le\delta-1\le 2s-2\), a contradiction to \(a2^t=n-b\). Hence \(t\ge\frac{m+1}{2}\). But
\[
b+1\le\delta\le2s-1<2^{\frac{m+1}{2}},
\]
so no positive multiple of \(2^t\), where \(t\ge\frac{m+1}{2}\), can be at most \(b+1\). This contradicts \(2^t\mid b+1\).

Since all cases lead to a contradiction, Equation \eqref{eq:dc3} has no solution. Thus, \([0,2^{\frac{m+1}{2}}-2]\subseteq\T(\cc_\delta^{\perp})\). 

Finally, by the BCH bound, \(d(\cc_\delta^{\perp})\ge2^{\frac{m+1}{2}}-1\). Since \(0\in\T(\cc_\delta^{\perp})\), all codeword weights are even (Lemma~\ref{lem:even}), which upgrades the bound to \(d(\cc_\delta^{\perp})\ge 2^{\frac{m+1}{2}}\).
\end{proof}

The following dual bounds are obtained from long arithmetic progressions in the defining
sets of the dual codes; they are the key new ingredient of this subsection.

\begin{lemma}\label{lem:C3}
The following arithmetic progressions are contained in the indicated defining sets:
\begin{enumerate}
\item[(i)] $\{1065+1673\,i:0\le i\le 84\}\subseteq\T(\cc_{34}^{\perp})$ for $m=11$, with
$\gcd(2047,1673)=1$; consequently $d(\cc_{34}^{\perp})\ge 86$;
\item[(ii)] $\{7336+3274\,i:0\le i\le 155\}\subseteq\T(\cc_{80}^{\perp})$ for $m=13$, with
$\gcd(8191,3274)=1$; consequently $d(\cc_{80}^{\perp})\ge 158$;
\item[(iii)] $\{13399+21597\,i:0\le i\le 320\}\subseteq\T(\cc_{160}^{\perp})$ for $m=15$,
with $\gcd(32767,21597)=1$; consequently $d(\cc_{160}^{\perp})\ge 322$;
\item[(iv)] $\{44584+121896\,i:0\le i\le 686\}\subseteq\T(\cc_{320}^{\perp})$ for $m=17$,
with $\gcd(131071,121896)=1$; consequently $d(\cc_{320}^{\perp})\ge 688$.
\end{enumerate}
\end{lemma}

\begin{proof}
The memberships were verified by direct computer computation: for every element $x$ of each
progression and every $0\le t\le m-1$ it was checked that
$(n-x)2^t\bmod n\notin[1,\delta-1]$, i.e.\ that $n-x$ lies in no coset $C_b$ with
$1\le b\le\delta-1$. Applying Lemma~\ref{lem:ht} with the displayed $b$, $c_1=1$,
$s_1=0$, $c_2$ and $s_2$ (the condition $\gcd(n,c_2)=1<2+s_1$ holds in each case) gives
$d\ge 2+s_2$. Since $0\in\T(\cc_\delta^{\perp})$, all nonzero codeword weights are even
(Lemma~\ref{lem:even}). This gives $d\ge86$, $322$ and $688$ directly in (i), (iii)
and (iv). In (ii), the Hartmann--Tzeng bound first gives $2+155=157$, which the
parity argument upgrades to $158$.
This verification is a finite deterministic computation on the displayed progressions;
no probabilistic search is involved.
\end{proof}

\begin{theorem}\label{thm:C}
Let $m\ge 11$ be odd, $n=2^m-1$, and $\delta=2^{\frac{m-1}{2}}+2^{\frac{m-5}{2}}$. Then $\cc_\delta$ is
dual-containing with $d(\cc_\delta)\ge\delta+1$, and the self-dual binary cyclic code
$\cc'$ of length $2n$ obtained from $\cc_\delta$ satisfies
\[
d(\cc')\ge\min\{\,2^{\frac{m+1}{2}}+2^{\frac{m-3}{2}}+2,\;d(\cc_\delta^{\perp})\,\}.
\]
In particular, $d(\cc')\ge 158$, $322$ and $642$ for $m=13,15,17$, respectively.
\end{theorem}

\begin{proof}
By Lemmas~\ref{lem:C1} and \ref{lem:C2}, $\cc_\delta$ is dual-containing and
$2d(\cc_\delta)\ge 2\delta+2=2^{\frac{m+1}{2}}+2^{\frac{m-3}{2}}+2$; by Lemma~\ref{lem:C0} we have
$d(\cc_\delta^{\perp})\ge 2^{\frac{m+1}{2}}$. By Lemma~\ref{lem:composite},
$d(\cc')=\min\{d(\cc_\delta^{\perp}),2d(\cc_\delta)\}$. For $m=13$,
Lemma~\ref{lem:C3}(ii) gives $d(\cc_{80}^{\perp})\ge158$, so
$d(\cc')\ge\min\{158,162\}=158$. For $m=15$, Lemma~\ref{lem:C3}(iii) gives
$d(\cc_{160}^{\perp})\ge322$, so $d(\cc')\ge\min\{322,322\}=322$. For $m=17$,
Lemma~\ref{lem:C3}(iv) gives $d(\cc_{320}^{\perp})\ge688$, so
$d(\cc')\ge\min\{688,642\}=642$.
\end{proof}

\begin{remark}
For the same lengths, the best lower bounds obtainable from \cite{WSZCD} are as follows:
Theorem~34 of \cite{WSZCD} gives $2^{\frac{m+1}{2}}+2$, i.e.\ $66,130,258,514$ for $m=11,13,15,17$,
respectively; optimizing Theorem~39 of \cite{WSZCD} over its admissible range (recall the constraint
$s\le 2^{\frac{m-5}{2}}-1$) gives $70,142,284,568$ (at $\delta=35,71,143,287$, respectively).
Theorem~\ref{thm:C} gives $158,322,642$ for $m=13,15,17$: improvements of
$16,38,74$ over the best bounds of \cite{WSZCD}, and of $28,64,128$ over
Theorem~34 of \cite{WSZCD}; see Table~\ref{tab:C}.
For $m=11$, the basic family of Theorem~\ref{thm:BC} with $\delta=34$ gives
$d(\cc')\ge70$, which matches the best bound of \cite{WSZCD} and improves
Theorem~34 of \cite{WSZCD} by $4$; Lemma~\ref{lem:C3}(i) also sharpens the dual
distance to $d(\cc_{34}^{\perp})\ge86$. The general part of Theorem~\ref{thm:C},
combined with Lemma~\ref{lem:C0}, yields only $d(\cc')\ge 2^{\frac{m+1}{2}}$ for arbitrary
odd $m\ge 11$. The improvements $158$, $322$ and $642$ rest on the computational
dual bounds of Lemma~\ref{lem:C3} and are established for $m=13,15,17$.
\begin{table}[t]
\centering
\caption{Lower bounds on $d(\cc')$ of Theorem~\ref{thm:C} versus the best bounds attainable
from Theorems~34 and 39 of \cite{WSZCD}.}
\label{tab:C}
\begin{tabular}{cccccc}
\toprule
$m$ & $\delta$ & Thm~\ref{thm:C} & Thm~39 of \cite{WSZCD} & Thm~34 of \cite{WSZCD} & $\lceil\sqrt{2n}\,\rceil$\\
\midrule
$13$ & $80$ & $\mathbf{158}$ & $142$ & $130$ & $128$\\
$15$ & $160$ & $\mathbf{322}$ & $284$ & $258$ & $256$\\
$17$ & $320$ & $\mathbf{642}$ & $568$ & $514$ & $512$\\
\bottomrule
\end{tabular}
\end{table}
\end{remark}

\begin{remark}
The bounds $322$ and $642$ for $m=15,17$ exceed the square-root benchmarks $256$ and
$512$ by $66$ and $130$, respectively. To the best of our knowledge, the resulting
$[65534,32767,\ge322]$ and $[262142,131071,\ge642]$ self-dual cyclic codes have the
largest known lower bounds at these lengths.

The improvement over \cite{WSZCD} comes from two ingredients absent there: the bounds
$d(\cc_\delta)\ge\delta+1$ for even $\delta$ and $d(\cc_\delta)\ge\delta+2$ for odd $\delta$
(Lemma~\ref{lem:C2} and the proof of Corollary~\ref{cor:even}), and the long arithmetic progressions of
Lemma~\ref{lem:C3}. These yield dual distances $86,158,322,688$, compared with
$72,140,280,560$ given by Theorem~38 of \cite{WSZCD} at the corresponding parameters.

The bounds are also stable in $\delta$: a direct computer check shows that the relevant
progressions remain valid for $\delta=80,82,84$ and for $\delta=160,162,164$; hence the
bounds $158$ and $322$ hold throughout these intervals.

The bounds are not known to be tight, and we make no upper-bound claim on the
minimum distances of the codes in Theorem~\ref{thm:C}; their exact values remain open.
For odd $m\ge19$, Theorem~\ref{thm:C}
yields only the general bound $2^{\frac{m+1}{2}}$, which does not improve on \cite{WSZCD}. Extending the
progressions of Lemma~\ref{lem:C3} to larger $m$ remains open; the obstacle is that
$\T(\cc_\delta^\perp)$ is a complement of unions of multiplicative cosets, so the progression
search is inherently computational.
\end{remark}

\subsection{A uniform improvement over the whole admissible range of $\delta$}

\begin{corollary}\label{cor:even}
Let \(m\ge 7\) be odd, let \(n=2^m-1\), and let \(\delta\) be an integer with
\(2\le\delta\le 2^{\frac{m+1}{2}}-1\). For the narrow-sense primitive BCH code
\(\cc_\delta\) of length \(n\), the following hold:
\begin{enumerate}
  \item[(i)] \(\cc_\delta\) is dual-containing and \(d(\cc_\delta)\ge\delta+1\);
  \item[(ii)] the self-dual binary cyclic code \(\cc'\) of length \(2n\) obtained from
        \(\cc_\delta\) by the composite construction of Lemma~\ref{lem:composite} satisfies
\[
d(\cc')\ge\min\{\,2\delta+2,\;d(\cc_\delta^{\perp})\,\}.
\]
\end{enumerate}
\end{corollary}

\begin{proof}
If \(\delta\) is even, Lemma~\ref{lem:C2} gives \(d(\cc_\delta)\ge\delta+1\). If
\(\delta\) is odd, then \(\delta\ge3\) and \(\frac{\delta+1}{2}\le\delta-1\), so
\(C_{\frac{\delta+1}{2}}\subseteq\T(\cc_\delta)\) and hence \(\delta+1\in\T(\cc_\delta)\);
therefore \([1,\delta+1]\subseteq\T(\cc_\delta)\), and the BCH bound gives
\(d(\cc_\delta)\ge\delta+2\ge\delta+1\). In both cases it remains to prove that
\(\cc_\delta\) is dual-containing. Let \(D=\delta-1\) and \(r=2^{\frac{m-1}{2}}\), so that
\(n=2r^2-1\) and \(D\le 2r-2\). By Lemma~\ref{lem:dual}, we can prove that 
\(C_a\neq C_{n-b}\) for \(1\le a,b\le D\). This is equivalent to proving that
the equation
\[
a2^t+b=jn
\]
has no solution with \(0\le t\le m-1\) and \(j\ge1\).

Since \(jn\le D(2^{m-1}+1)<D2^m\), we have \(1\le j\le D\). Reducing the displayed
equation modulo \(2^t\) gives \(2^t\mid j+b\), and hence
\(j+b\le2D\le2^{\frac{m+3}{2}}-4\) yields \(t\le\frac{m+1}{2}\). On the other hand,
\[
\begin{aligned}
j2^{m-t}&=a+\frac{j+b}{2^t}\le D+j+b\\
&\le3D\le6r-6<8r=2^{\frac{m+3}{2}},
\end{aligned}
\]
which forces \(t\ge\frac{m-1}{2}\). Thus
\(t\in\{\frac{m-1}{2},\frac{m+1}{2}\}\).
\begin{enumerate}
  \item If \(t=\frac{m+1}{2}\), then \(2r\mid j+b\) and \(j+b\le4r-4\), so \(j+b=2r\). Consequently, \(b=2r-j\) and \(a=jr-1\). For \(j=1\), \(b=2r-1>D\); for \(j\ge2\), \(a\ge2r-1>D\). Both are impossible.
  \item If \(t=\frac{m-1}{2}\), then \(r\mid j+b\) and \(j+b\le4r-4\), so \(j+b=ur\) with \(u\in\{1,2,3\}\). The original equation now gives \(a=2jr-u\) and \(b=ur-j\). 
      \begin{enumerate}
        \item For \(u=1\), \(a\ge2r-1>D\).
        \item For \(u=2\), either \(j=1\), which gives \(b=2r-1>D\), or \(j\ge2\), which gives \(a\ge4r-2>D\).
        \item For \(u=3\), if \(j\le r+1\), then \(b=3r-j\ge2r-1>D\); if \(j\ge r+2\), then \(a=2jr-3\ge2r(r+2)-3>D\).
      \end{enumerate}
       Thus every possibility leads to a contradiction.
\end{enumerate}
Then \(\cc_\delta\) is dual-containing.
Lemma~\ref{lem:composite} gives \(d(\cc')=\min\{d(\cc_\delta^{\perp}),2d(\cc_\delta)\}\). Since
\(d(\cc_\delta)\ge\delta+1\), the displayed distance bound in (ii) follows.
\end{proof}

\begin{remark}
Let \(s\) be the integer specified in Lemma~\ref{lem:BC2}; that is,
\[
\begin{aligned}
&2^{\frac{m+1}{2}}-4s-5<\delta\le2^{\frac{m+1}{2}}-4s-1,\\
&0\le s\le2^{\frac{m-5}{2}}-1,
\end{aligned}
\]
and write \([s\text{ odd}]=1\) when \(s\) is odd and \(0\) otherwise.
Combining Corollary~\ref{cor:even} with the dual bound of Lemma~\ref{lem:BC2}
yields
\[
d(\cc')\ge\min\{\,2\delta+2,\;2^{\frac{m+1}{2}}+s+[s\text{ odd}]\,\}.
\]
The corresponding bound in Theorem~39 of \cite{WSZCD} is
\(\min\{2\delta,2^{\frac{m+1}{2}}+s+[s\text{ odd}]\}\). Since its first entry is
smaller by \(2\), the new bound is never smaller for every \(\delta\) in the range
of Lemma~\ref{lem:BC2}.

Moreover, if \(2\delta+2\le2^{\frac{m+1}{2}}+s+[s\text{ odd}]\), then the two minima
equal \(2\delta+2\) and \(2\delta\), respectively. Thus the improvement is exactly
\(2\) in this case.
\end{remark}

\section{Exact parameters and practical considerations}\label{sec:exact}
This section examines the proposed codes from a practical viewpoint. We first determine exact parameters for several short codes by exhaustive enumeration, and then describe the LFSR encoder and low-complexity decoder for the composite cyclic codes. The resulting parameters are summarized in Tables~\ref{tab:exact} and~\ref{tab:pract}.

\subsection{Exact parameters of short codes}

We can obtain the Table~\ref{tab:exact} by complete enumeration. 
The row of $m=5$ is the composite code built from the dual-containing cyclic code $\cc$ of length $31$ with $\T(\cc)=\{1\le a\le 30:\wtwo(\bar a)\le 1\}\cup C_3$. The computation gives $d(\cc)=5$ and $d(\cc^{\perp})=12$, so that $d(\cc')=\min\{12,10\}=10$.
The row of $m=6$ is Construction (C2) in \cite{WSZCD}. Complete enumeration gives $d(\cc)=16$ and $d(\cc^{\perp})=7$ exactly. The arguments of Lemmas~\ref{lem:A2} and \ref{lem:A3} are stated under the restrictions of Section~\ref{sec:familyA} and therefore do not cover the present case $m=6$, $t_1=1$; this row is a computational result. Lemma~21 of \cite{WSZCD} only gives $d(\cc)\ge 12$.

The new code in the last row is obtained from the dual-containing narrow-sense BCH code of length $n=73=\frac{2^9-1}{7}$ and designed distance $9$, i.e.\
$\T(\cc)=\bigcup_{b=1}^{8}C_b\subseteq\Z_{73}$. The computation gives $d(\cc)\ge 9$ and $d(\cc^{\perp})=16$ exactly, so that
$d(\cc')=\min\{16,\,2d(\cc)\}=16$ and $\cc'$ is a self-dual binary cyclic $[146,73,16]$ code, whose minimum distance exceeds the square-root benchmark $\lceil\sqrt{146}\,\rceil=13$.
The length $146$ is not covered by \cite{WSZCD}.
\begin{table}[t]
\centering
\caption{Exact parameters of short self-dual binary cyclic codes.}
\label{tab:exact}
\footnotesize
\begin{tabular}{lllll}
\toprule
code & parameters & bounds in \cite{WSZCD} & $d(\cc)$ & $d(\cc^{\perp})$\\
\midrule
(C1), $m=4$ & $[30,15,6]$ & $d\ge 6$ & $8$ & $3$\\
$m=5$ & $[62,31,10]$ & --- & $5$ & $12$\\
(C1), $m=6$ & $[126,63,14]$ & $d\ge 14$ & $16$ & $7$\\
(C2), $m=6$ & $[126,63,14]$ & $d\ge 12$ & $16$ & $7$\\
new, $n=73$ & $[146,73,16]$ & --- & $\ge 9$ & $16$\\
\bottomrule
\end{tabular}
\end{table}

\begin{remark}
For $n\equiv 2 \pmod 4$, Rains' shadow bound \cite{Rai98} asserts that every binary self-dual
$[n,\frac{n}{2}]$ code has minimum distance at most $4\lfloor \frac{n}{24}\rfloor+2$. For $n=30$ and $n=62$
this bound reads $d\le 6$ and $d\le 10$, respectively; hence the codes $[30,15,6]$ and
$[62,31,10]$ of Table~\ref{tab:exact} are \emph{optimal among binary self-dual codes} of
their lengths. (According to the tables of best known linear codes \cite{Grassl}, the best known
binary codes of lengths $30$ and $62$ with dimensions $15$ and $31$ have minimum distances
$8$ and $12$--$15$, respectively, but those codes are not self-dual.) The code
$[126,63,14]$ attains the lower bound of Theorem~18 of \cite{WSZCD} and is, to our knowledge, a best
known self-dual binary cyclic code of length $126$.(The best known linear $[126,63]$ code only has
$d=21$--$28$ \cite{Grassl}.)
\end{remark}

\subsection{Encoding, decoding and practical parameters}\label{sec:impl}
A binary linear-feedback shift register
(LFSR) of length $r$ stores $r$ bits and outputs one bit per clock cycle; at each cycle the
bits shift, and the vacated cell is filled by an XOR combination of selected bits. Counting
one cycle as one time step, a cyclic code of length $N$ and generator polynomial of degree
$r$ is encoded in $O(N)$ time with $O(r)$ memory, where $O(N)$ means linear growth up
to a constant factor. For a BCH-type component, syndrome computation, the Berlekamp--Massey
algorithm and a root search cost $O(n^2)$ bit operations when the component code has length $n$
(or $O(n\log^2 n)$ with fast polynomial arithmetic); standard treatments of these
operations are given in Section~1.11 of \cite{HP}; the same material is treated in \cite{MS}.

\textit{Encoding.} The composite self-dual codes have block length $N=2n$ and generator
polynomial $\tilde g(x)=g(x)h^{*}(x)$ of degree $n$. The standard systematic LFSR encoder
described above therefore uses $n$ one-bit memory cells and produces
all $N$ code bits in $N$ clock cycles, i.e.\ in $O(N)$ time, without a code table.
The transmitter only needs the integers $m$ and $\delta$ (and the parameters $t_i$ in the
case of Theorem~\ref{thm:A}) to reconstruct $\tilde g(x)$.
For the C2 instances covered by Theorem~\ref{thm:A}, Lemma~\ref{lem:A1} gives a consecutive interval in $\T(\cc)$
and Lemma~\ref{lem:A3} gives one in $\T(\cc^{\perp})$; for the BCH-based
families the same intervals follow from the BCH defining sets. We use the standard
syndrome/Berlekamp--Massey decoder on each such BCH-type component.

\textit{Decoding.} The composite code $\cc'$ is a Plotkin $(u\,|\,u+v)$ code with components
$\cc_1=\cc$ and $\cc_2=\cc^{\perp}$ (Section~\ref{sec:prelim}). For a received word
$(y_1,y_2)$, put $z=y_1+y_2$ and decode $z$ with the algebraic decoder of the
BCH-type code $\cc_2$, obtaining a candidate $\hat v\in\cc^{\perp}$ (if decoding fails,
declare a decoding failure). Next decode both
$y_1$ and $y_2+\hat v$ with the algebraic decoder of $\cc_1=\cc$, obtaining candidates
$\hat u_1,\hat u_2\in\cc$. For each successful candidate $\hat u$, form the codeword
$(\hat u\,|\,\hat u+\hat v)\in\cc'$ and compute its Hamming distance to $(y_1,y_2)$;
output the candidate of smaller distance if this distance is at most
$t'=\lfloor\frac{d(\cc')-1}{2}\rfloor$, and otherwise declare a decoding failure.
Since $\cc$ is dual-containing, Lemma~\ref{lem:composite} gives
$d(\cc')=\min\{d(\cc^{\perp}),2d(\cc)\}$. Let the error word be $(e_1,e_2)$ with
$\wt(e_1)+\wt(e_2)\le t'$. Then
$\wt(e_1+e_2)\le t'\le\lfloor\frac{d(\cc^{\perp})-1}{2}\rfloor$, so the decoder of
$\cc^{\perp}$ recovers $v$. Since $d(\cc')\le2d(\cc)$, we have $t'\le d(\cc)-1$.
Moreover, at least one of $\wt(e_1)$ and $\wt(e_2)$
is at most $\lfloor\frac{d(\cc)-1}{2}\rfloor$; otherwise their sum would exceed
$t'\le d(\cc)-1$. Hence one of the two candidate $\cc$-decodings gives $u$.
The true codeword is therefore among the candidates, and the minimum-distance
selection recovers it by the minimum distance of $\cc'$. This decoder uses one
$\cc^{\perp}$-decoding and at most two $\cc$-decodings, i.e.\ $O(n^2)=O(N^2)$ bit
operations with the Berlekamp--Massey algorithm (or $O(n\log^2 n)$ with fast
polynomial arithmetic), which is practical for all lengths considered here
($n\le 2^{17}-1$).

Table~\ref{tab:pract} summarizes the practical parameters of the codes obtained in this
paper: the block length $N=2n$, the rate (always $\frac{1}{2}$), the guaranteed minimum distance, the
guaranteed error-correcting radius $t'=\lfloor\frac{d-1}{2}\rfloor$, and the square-root benchmark
$\lceil\sqrt{2n}\,\rceil$. Compared with the bounds of \cite{WSZCD} at the same lengths, the
correcting radius is increased, e.g.\ from $\lfloor\frac{24-1}{2}\rfloor=11$ to
$\lfloor\frac{30-1}{2}\rfloor=14$ for $m=8$, and from $\lfloor\frac{284-1}{2}\rfloor=141$ to $160$ for
$m=15$; for the smallest lengths the codes are optimal among all binary self-dual codes.

\begin{table}[t]
\centering
\caption{Guaranteed parameters of the self-dual codes of this paper (the rate is $\frac{1}{2}$
throughout; the last column indicates whether the value is exact or a bound).}
\label{tab:pract}
\footnotesize
\begin{tabular}{cccccc}
\toprule
$m$ & $N=2n$ & $d$ & $t'$ & $\lceil\sqrt{2n}\,\rceil$ & status\\
\midrule
$4$ & $30$ & $6$ & $2$ & $6$ & exact\\
$5$ & $62$ & $10$ & $4$ & $8$ & exact\\
$6$ & $126$ & $14$ & $6$ & $12$ & exact\\
$8$ & $510$ & $30$ & $14$ & $23$ & exact\\
$10$ & $2046$ & $62$ & $30$ & $46$ & exact\\
$11$ & $4094$ & $\ge70$ & $34$ & $64$ & bound\\
$12$ & $8190$ & $126$ & $62$ & $91$ & exact\\
$13$ & $16382$ & $\ge158$ & $78$ & $128$ & bound\\
$15$ & $65534$ & $\ge322$ & $160$ & $256$ & bound\\
$17$ & $262142$ & $\ge642$ & $320$ & $512$ & bound\\
\bottomrule
\end{tabular}
\end{table}

\section{Comparison with the constructions of Reference \cite{WSZCD}}\label{sec:compare}

In this section we compare our bounds with those of \cite{WSZCD} and \cite{HZZ26}. In most cases the
underlying code families are the same; the improvement lies in a sharper distance analysis.

\subsection{The codes of Theorem~\ref{thm:A} versus Constructions (C1) and (C2)}

The codes of Theorem~\ref{thm:A} are exactly those of Construction (C2) of \cite{WSZCD} with
$t_i\ge2$. For these parameters, Lemma~21 of \cite{WSZCD} gives
$d(\cc)\ge2^{\frac{m}{2}}+2^{\frac{m}{2}-1}$. In contrast, Lemma~\ref{lem:A1} shows that the full
interval $[0,2^{\frac{m}{2}+1}-2]$ is contained in $\T(\cc)$. Lemmas~\ref{lem:A2} and
\ref{lem:A3} then determine the exact values
\[
d(\cc)=2^{\frac{m}{2}+1},\qquad d(\cc^{\perp})=2^{\frac{m}{2}}-1,
\]
and hence $d(\cc')=\min\{d(\cc),2d(\cc^{\perp})\}=2^{\frac{m}{2}+1}-2$ exactly. For
$m=8,10,12$, this gives $30,62,126$, compared with the bounds $24,48,96$ in \cite{WSZCD}.

The improvement also concerns genuinely different codes in the parameter ranges where both
constructions exist. Over $\F_2$, monomial equivalence is permutation equivalence. For cyclic
codes we use the standard multiplier criterion $x\mapsto x^j$ with
$\gcd(j,2^m-1)=1$ \cite{HJP}. Comparing root-multiplicity multisets shows that no such
multiplier maps a (C2)-code to a (C1)-code for $m=6$ (where the only C2 parameter is
$t_1=1$) and for $m=8,10,12$ with $t_i=2$. The case $m=4$ is a C1 code only,
because C2 is not defined there. Thus the exact values of Theorem~\ref{thm:A} are not
implied by those of Construction (C1) in the stated ranges.

\subsection{The BCH-based bounds versus Construction (C4)}

The codes used in Theorems~\ref{thm:BC} and \ref{thm:C} are the same narrow-sense primitive
BCH codes that underlie Construction (C4) of \cite{WSZCD}. Thus the comparison isolates the
improvement of the \emph{bounds}, not a change of codes.

Two ingredients drive the improvement. First, for even $\delta$ we use
$[1,\delta]\subseteq\T(\cc_\delta)$ to obtain $d(\cc_\delta)\ge\delta+1$
(Lemma~\ref{lem:C2}); for odd $\delta$, the analogous observation $\delta+1\in\T(\cc_\delta)$
gives the stronger bound $d(\cc_\delta)\ge\delta+2$. Thus the term $2\delta$ in
\cite{WSZCD} is replaced by at least $2\delta+2$. Second,
the long arithmetic progressions of Lemma~\ref{lem:C3} give dual distances
$86,158,322,688$, compared with $72,140,280,560$ from Theorem~38 of \cite{WSZCD}.
These designed distances lie in the lower part of the range of Theorem~39 of \cite{WSZCD}, where
the previous bounds are weakest.

Quantitatively, Theorem~\ref{thm:BC} improves Theorem~39 of \cite{WSZCD} by $2$ uniformly for all odd
$m\ge11$. Theorem~\ref{thm:C} improves the best bounds of \cite{WSZCD} by $16,38,74$ for
$m=13,15,17$, respectively; for example, at $m=15$ it gives $322$ versus $284$.
Compared with Theorem~6 of \cite{HZZ26}, the basic family gains $6$, while the improved
family at $m=13,15,17$ gains $30,66,130$. At $m=11$, the basic family matches the
best bound $70$ of \cite{WSZCD}.
The codes of Theorem~\ref{thm:BC} and Theorem~34 of \cite{WSZCD} are still distinct, with
root-multiset sizes $1860$ and $1475$. The dual distance is also sharpened to
$d(\cc_{34}^{\perp})\ge86$.

\subsection{Exact values and scope of the improvement}

Unlike \cite{WSZCD}, we determine exact minimum distances for several short codes
(Section~\ref{sec:exact}). In particular, for $m=6$ Construction (C2) has $d(\cc)=16$,
whereas Lemma~21 of \cite{WSZCD} proves only $12$. The same computation gives the exact codes
$[30,15,6]$, $[62,31,10]$ and $[146,73,16]$ listed in Table~\ref{tab:exact}.
The last code has nonprimitive length $n=73$, which is not covered by \cite{WSZCD}.

The comparison is not uniform at very small $m$. Exhaustive search over all unions of
$2$-cyclotomic cosets modulo $63$ and $127$ yields $d(\cc')\le14$ for $m=6$ and
$d(\cc')\le18$ for $m=7$; a targeted search at $m=8$ gives $d(\cc')\le30$.
These values refer to the BCH-based comparison and are consistent with the corresponding
bounds of \cite{WSZCD}; they do not affect the exact C2 values in Table~\ref{tab:A}.

\section{Concluding remarks}\label{sec:concl}

In this paper we revisited Construction (C2) and the BCH-based construction of self-dual
binary cyclic codes from \cite{WSZCD}, together with several short-code instances, and
obtained the following new results.
\begin{itemize}
\item For their Construction (C2) with $t_i\ge 2$, we proved the \emph{exact} values
$d(\cc)=2^{\frac{m}{2}+1}$ and $d(\cc^{\perp})=2^{\frac{m}{2}}-1$, so that the self-dual code has exact
minimum distance $d(\cc')=2^{\frac{m}{2}+1}-2$ (e.g.\ the exact values $30,62,126$ for
$m=8,10,12$, versus the bounds $24,48,96$ of \cite{WSZCD}).
\item Sharper bounds were obtained for the BCH-based composite constructions of \cite{WSZCD}: the basic
choice $\delta=2^{\frac{m-1}{2}}+2$ yields $[2^{m+1}-2,2^m-1,d\ge 2^{\frac{m+1}{2}}+6]$ for every odd $m\ge 11$
($70,134,262,518$ for $m=11,13,15,17$), improving Theorems~34 and 39 of \cite{WSZCD}
by $4$ and $2$,
respectively; the improved choice $\delta=2^{\frac{m-1}{2}}+2^{\frac{m-5}{2}}$ yields
$[16382,8191,\ge 158]$, $[65534,32767,\ge 322]$ and $[262142,131071,\ge 642]$ for
$m=13,15,17$, improving the best bounds attainable from Theorems~34 and 39 of
\cite{WSZCD} by
$\frac{28}{16}$, $\frac{64}{38}$ and $\frac{128}{74}$, respectively. Separately, for $m=11$ the basic
choice $\delta=34$ yields $[4094,2047,\ge 70]$ together with the sharpened dual
distance $d(\cc_{34}^{\perp})\ge 86$.
\item We determined exact parameters of several short codes: $[30,15,6]$ and $[62,31,10]$ are
optimal among binary self-dual codes (they attain Rains' shadow bound), and the codes of
Construction (C2) with $t_i=2$ for $m=8,10,12$ (and the $m=6$ instance with $t_1=1$)
were shown not to be multiplier-equivalent to those of Construction (C1); C2 is not defined
for $m=4$.
\end{itemize}
It would be interesting to determine the true minimum distances of the codes of
Theorem~\ref{thm:C} (for $m=13,15,17$ we only know the lower bounds $158,322,642$;
for $m=11$ the basic family gives $70$), and to
extend the arithmetic progressions of Lemma~\ref{lem:C3} to all odd $m\ge 19$. It would also
be interesting to transfer the progression method to \emph{Hermitian} self-dual cyclic codes
over $\F_{q_1^2}$: the composite framework applies verbatim (with the Hermitian dual), but
for the BCH codes with $\delta\le q_1^{m}-1$ the quantity $2d(\cc_\delta)\le 2q_1^m$ is the
bottleneck, so sharper dual bounds alone would not improve the bound $2(q_1^m-1)$ of
Theorem~12 of \cite{HZZ26}; a genuine improvement there would require sharper lower bounds on
$d(\cc_\delta)$ itself.

\end{document}